\documentclass[aps,prl,twocolumn,preprintnumbers,amsmath,amssymb,superscriptaddress]{revtex4-2}

\usepackage{color}
\usepackage[colorlinks=true,citecolor=blue,linkcolor=blue,urlcolor=blue]{hyperref}
\usepackage[capitalize]{cleveref}
\usepackage{graphicx,xcolor}% Include figure files
\usepackage{bm}% bold math
\usepackage{orcidlink}

\makeatletter
\renewcommand{\fnum@figure}{FIG. \thefigure}
\makeatother

\newif\ifwithSM
\withSMtrue
\begin{document}

\title{Emergent phase from competing order-by-disorder mechanisms}
%in a frustrated XY magnet
%\title{Vacancy disorder and the emergence of a continuous-angle phase in a frustrated XY magnet}

\author{Pulloor Kuttanikkad Vishnu \orcidlink{0009-0005-7165-5586}}
\affiliation{Department of Physics, Indian Institute of Technology Madras, Chennai 600036, India}
\affiliation{Center for Quantum Information, Communication and Computation (CQuICC), Indian Institute of Technology Madras, Chennai 600036, India}
\affiliation{Department of Physics, National Taiwan University, Taipei 10617, Taiwan}
\author{Pranay Patil \orcidlink{0000-0002-4554-6539}}
\affiliation{Department of Physics, Indian Institute of Technology Madras, Chennai 600036, India}
\affiliation{Center for Quantum Information, Communication and Computation (CQuICC), Indian Institute of Technology Madras, Chennai 600036, India}

\author{Rajesh Narayanan \orcidlink{0000-0002-4312-8915}}
\affiliation{Department of Physics, Indian Institute of Technology Madras, Chennai 600036, India}
\affiliation{Center for Quantum Information, Communication and Computation (CQuICC), Indian Institute of Technology Madras, Chennai 600036, India}

\author{Thomas Vojta \orcidlink{0000-0002-1941-2748}}
 % \email{vojtat@mst.edu}
 \affiliation{Department of Physics, Missouri University of Science and Technology, Rolla, Missouri 65409, USA}

\author{Jos\'e A. Hoyos \orcidlink{0000-0003-2752-2194}}
%\email{}
\affiliation{Instituto de F\'{i}sica de S\~ao Carlos, Universidade de S\~ao Paulo,  S\~ao Carlos, SP 13560-970, Brazil}

\date{\today}

\begin{abstract}
Order-by-disorder denotes mechanisms by which thermal, quantum, or structural fluctuations stabilize a specific ordered state in a system that otherwise has many degenerate states. We report that the competition between two order-by-disorder mechanisms can induce a distinct ordered phase that differs from the phases selected by each mechanism individually. We demonstrate this phenomenon in the frustrated square-lattice $J_1$--$J_2$ XY model. Thermal order-by-disorder selects collinear states, whereas vacancies energetically favor anticollinear states. The competition between these mechanisms produces an intermediate phase between the collinear nematic and anticollinear spin-vorticity density wave phases.  This vestigial phase features an oblique vector-chiral order that breaks a $\mathbb{Z}_2 \times \mathbb{Z}_2$ symmetry and changes continuously with temperature. We study this phase via  Monte Carlo simulations, supported by a renormalized mean-field theory, and we consider its stability against random field effects. We then discuss general conditions under which this phase can exist as well as applications to other classical and quantum many-particle systems.
\end{abstract}

\maketitle

%%%%%%%%%%%%%%%%%%%%%%%%%%%%%%%%%%%%%%%%%%%%%%%%%%%%%%%%%%%%%%%%%
\paragraph{Introduction. --}
%%%%%%%%%%%%%%%%%%%%%%%%%%%%%%%%%%%%%%%%%%%%%%%%%%%%%%%%%%%%%%%%%
Fluctuations in many-particle systems usually weaken or suppress long-range ordered states of matter. Exceptions are provided by the so-called order-by-disorder (ObD) phenomena wherein fluctuations pick out an ordered state (or a sub-manifold of states) from a family of otherwise accidentally degenerate states. There are several mechanisms that can lead to ObD phenomena. Thermal ObD pertains to the entropic selection in which the accidental degeneracy is lifted via thermal fluctuations \cite{villain_bidaux_jpf_1980,shender_SJETP_1982,henley_jpa_88,henley_prl_89}. An example of thermal ObD is found in the frustrated antiferromagnet Gd$_2$Ti$_2$O$_7$ \cite{javanparast_hao_prl_2015,PaddisonNPJ}. Recently, a similar mechanism, dubbed non-thermal ObD,  has been identified in nonequilibrium situations \cite{Grandietal25}.

Within quantum ObD, quantum fluctuations lift a classical degeneracy via the selection of states that minimize the total zero-point energy. A paradigmatic example is provided by the pyrochlore magnet Er$_2$Ti$_2$O$_7$ \cite{savaryPRL} for which quantum fluctuations lift the classical $O(2)$ degeneracy and select the observed ordered state. A similar ObD mechanism presents itself in the Kitaev-proximate material BaCo$_2$(AsO$_4$)$_2$  \cite{Lee2025}. More broadly, quantum fluctuations are known to induce or stabilize numerous novel phases. For example,  spin fluctuations are a primary driver of the nematic phase in most iron-based superconductors \cite{FernandesChubukovSchmalian14}. Strong quantum fluctuations in ferromagnetic metals either favor helimagnetic order or drive the ferromagnetic transition first order \cite{VBNK96,BelitzKirkpatrickVojta97,*BelitzKirkpatrickVojta99}. This so-called BKV mechanism has been interpreted as a fermionic version of quantum ObD \cite{annurev-conmatphys-033117-053925}.

In addition to thermal and quantum fluctuations, quenched spatial inhomogeneities can also select specific ordered states out of a set of degenerate states, e.g., in frustrated magnets where vacancies often energetically prefer noncollinear or noncoplanar states \cite{henley_prl_89,maryasin_zhiomirsky_prl_2013,smirnov_soldatov_prl_2017,weber_mila_prb_12,miranda_almeida_prb_21,letouze_viot_prl_2025,dey_andrade_prb_2020,lupo_roberts_prb_2019,consoli_vojta_prb_2024}.

Even though each of these ObD scenarios has received considerable attention in the literature, much less is known about situations in which two different ObD mechanisms compete by selecting different subsets of states.
This Letter is devoted to understanding in detail one such scenario, viz., the competition between thermal ObD and structural (inhomogeneity-driven) ObD in frustrated magnets. Specifically, we study the classical square-lattice $J_{1}$--$J_{2}$ XY model in the presence of site vacancies by large-scale Monte Carlo simulations, supported by an effective free energy derived from spin-wave theory.  Due to the Mermin-Wagner theorem \cite{MerminWagner66}, the $J_{1}$--$J_{2}$ XY model does not feature long-range spin order at any finite temperature, but a thermal ObD mechanism selects $\mathbb Z_2$ symmetric collinear states from the classically degenerate manifold~\cite{henley_jpa_88,henley_prl_89,weber_mila_prl_03}. This leads to a vestigial nematic phase where the $\mathbb{C}_4$ lattice symmetry is broken \cite{fernandes_orth_arcmp_2019}. On the other hand, site vacancies select $\mathbb Z_2$-symmetric anticollinear states via a structural ObD mechanism.  This leads to a different vestigial phase, the spin-vorticity density wave (SVDW)  in which the spin mirror symmetry is broken \cite{henley_jpa_88,henley_prl_89,weber_mila_prb_12}.

Thus, this system serves as an excellent testbed for the interplay between two dissimilar ObD mechanisms. We find that their competition induces a distinct phase between the nematic and SVDW phases.  This vestigial phase features a  $\mathbb{Z}_2 \times \mathbb{Z}_2$  oblique vector-chiral order that breaks both the $\mathbb C_4$ lattice rotation symmetry and mirror reflection symmetries.

In the remainder of the Letter, we first introduce the  $J_{1}$--$J_{2}$ XY model. We then derive a renormalized mean-field theory that captures the competition between the ObD mechanisms and yields the oblique vector-chiral order. Monte Carlo simulations are employed to confirm the intermediate phase and to explore its properties. We then discuss vestigial random field effects.  We conclude by discussing applications to other classical and quantum many-particle systems.

\begin{figure}
    \includegraphics[width=0.9\linewidth]{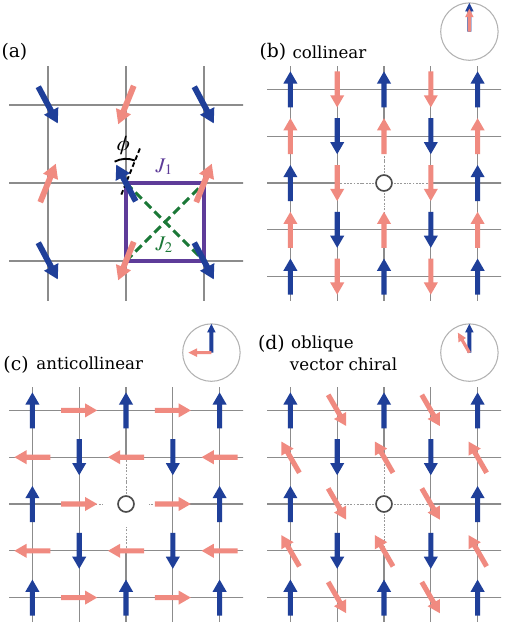}
    \caption{(a) Square lattice with  nearest-neighbor coupling $J_1$ and  next-nearest-neighbor coupling $J_2$. The spins in the A and B sublattices are shown in dark blue and light red, respectively. $\phi$ is the relative angle between the sublattice staggered magnetizations $\mathbf{M}_A$ and $\mathbf{M}_B$. (b), (c), and (d) Schematics of spin configurations around a vacancy ($\circ$) on sublattice A: (b) collinear, $\phi=0$; (c) anticollinear, $\phi=\pi/2$; (d) oblique vector-chiral, with $\phi$ varying with temperature between $0$ and $\pi/2$. Dashed lines mark the missing bonds. The dials show the directions of $\mathbf{M}_A$ and $\mathbf{M}_B$.}
    \label{fig:lattice_cartoon}
\end{figure}

%%%%%%%%%%%%%%%%%%%%%%%%%%%%%%%%%%%%%%%%%%%%%
\paragraph{Model. --}
%%%%%%%%%%%%%%%%%%%%%%%%%%%%%%%%%%%%%%%%%%%%%%%
A prototypical model for the competition between thermal ObD and structural ObD is the $J_{1}$--$J_{2}$ XY model with vacancies, defined on a square lattice of linear size $L$. It is described by the Hamiltonian
\begin{equation}
    H=-J_{1}\sum_{\langle i,j\rangle}\epsilon_{i}\epsilon_{j}\,\mathbf{S}_{i}\cdot\mathbf{S}_{j}
    + J_{2}\sum_{\langle\langle i,j\rangle\rangle}\epsilon_{i}\epsilon_{j}\,\mathbf{S}_{i}\cdot\mathbf{S}_{j}~.
    \label{eq.j1_j2-xy}
\end{equation}
Here, $\mathbf{S}_{i} = (\cos \theta_i, \sin \theta_i)$ is a classical planar (XY) spin. $J_{1} > 0$ is the ferromagnetic nearest-neighbor interaction whereas $J_{2}>0$ is the antiferromagnetic next-nearest-neighbor coupling, as shown in Fig.\ \ref{fig:lattice_cartoon}(a).

The vacancies are described by the quenched (time-independent) variables $\epsilon_i$ which can take values 0 (vacancy) or 1 (occupied site). To separate the structural ObD mechanism from other effects of quenched randomness including vestigial random fields, we first consider the case of periodic vacancy arrays (which have attracted considerable experimental attention  recently \cite{Saglam_nat_2022,Xiang_acs_2024}). We will return to the case of random vacancies later in this Letter.
Specifically, we place the vacancies on a square superlattice of even lattice constant $d$, and choose the system size $L$ to be an integer multiple of $d$. This results in a total vacancy number $N_v = L^2/d^2$ and vacancy concentration $p = N_v/L^2= 1/d^2$.

In the following, we focus on the frustrated regime $J_{2}/J_{1}>1/2$, where the ObD mechanisms occur. A crucial physical quantity is the relative angle $\phi$ between the staggered magnetizations of the two interpenetrating sublattices A and B [see Fig.\ \ref{fig:lattice_cartoon}(a)],
\begin{equation}
\mathbf{M}_A = \sum_{i \in A} (-1)^{x_i} \mathbf{S}_{i}~, \quad \mathbf{M}_B = \sum_{i \in B} (-1)^{x_i} \mathbf{S}_{i}~,
\label{eq:sub-M}
\end{equation}
where $x_i$ is the $x$-coordinate of site $i$.  In the absence of vacancies, earlier studies \cite{henley_jpa_88,henley_prl_89,loison_simon_prb_00} have shown that the ground state of this model hosts a continuous (accidental) $\mathbb O(2)$ degeneracy:  The spins on each of the two sublattices are  N\'eel-ordered, but the ground state energy is independent of the relative angle $\phi$. At nonzero temperatures, thermal ObD lifts this degeneracy down to $\mathbb{Z}_2$, with the collinear states $\phi=0$ or $\pi$ entropically selected, see Fig.~\ref{fig:lattice_cartoon}(b). While the Mermin-Wagner theorem forbids long-range N\'eel order of the spins at finite temperature ($\langle \mathbf{M}_A\rangle = \langle \mathbf{M}_B\rangle=0$), the discrete $\mathbb{Z}_2$ symmetry ($\phi=0$ vs.\ $\pi$) associated with this selection can still be broken, giving long-range vestigial order in $\phi$ characterized by nonzero spin nematicity, $\langle \mathbf{M}_A \cdot \mathbf{M}_B\rangle \ne 0$.

Vacancies give rise to a second, structural ObD mechanism that lifts the $\mathbb O(2)$ ground state degeneracy down to  $\mathbb{Z}_2$  \cite{henley_jpa_88,henley_prl_89,weber_mila_prb_12,fernandes_orth_arcmp_2019,meier_ding_npjqm_2018,miranda_almeida_prb_21}. It selects anticollinear spin configurations characterized by $\phi=\pm \pi/2$ (see Fig.\ \ref{fig:lattice_cartoon}(c)) from the degenerate ground state manifold. The discrete $\mathbb{Z}_2$
($\phi=-\pi/2$ vs.\ $\pi/2$) can be spontaneously broken, giving rise to the vestigial SVDW phase, characterized by nonzero vector chirality, $\langle \mathbf{M}_A \times \mathbf{M}_B\rangle \ne 0$. As the structural ObD involves energetic selection, but the thermal ObD
involves entropic selection, we expect SVDW order at lower temperatures and nematic order at higher temperatures in the presence of both mechanisms.

%%%%%%%%%%%%%%%%%%%%%%%%%%%%%%%%%%%%%%%%%%%%%%%%%
\paragraph{Renormalized mean-field theory --}
%%%%%%%%%%%%%%%%%%%%%%%%%%%%%%%%%%%%%%%%%%%%%%%%%%%
To analyze the competition between thermal and structural ObD, we follow the spin-wave approach of Henley and Prakash~\cite{henley_jpa_88,henley_prl_89} and derive an effective free energy theory for the frustrated $J_1$--$J_2$ model with a regular array of vacancies. To do so, we expand the Hamiltonian up to quadratic order in the
fluctuations $\delta \theta_i$ of the local spin angle about a ground state configuration $\{\theta_i\}$. This yields the approximate Hamiltonian
\begin{equation}
  H_{\rm SW} =  E_{0}+H_{\rm vac}+H_{\rm therm}~.
  \label{eq.expansion_ham}
\end{equation}
Here,  $E_{0}$ is the $\phi$-independent ground-state energy in the absence of vacancies. Vacancies induce a torque on the neighboring spins, leading to canting.
This effect is captured in $H_{\rm vac}$, which, after Fourier transformation, has a functional form
\begin{equation}
H_{\rm vac}
= \sin\phi\sum_{\mathbf q}
\eta_{-\mathbf q}\,\delta\theta_{\mathbf q}~,
\label{eq.torque}
\end{equation}
with $\eta_{\mathbf q}$ defined as
\begin{equation}
\eta_{\mathbf q}
= \frac{2J_1 L}{d^2}
(\cos q_y-\cos q_x)
\sum_{\mathbf G}\delta_{\mathbf q,\mathbf G},
\label{eq.torque_q}
\end{equation}
and $\mathbf{G}=2\pi(m,n)/d$ the wave vectors of the vacancy superlattice ($m,n=0,\ldots,d-1$).

For small vacancy concentration $p$, the thermal ObD contribution to $H_{\rm SW}$ can be approximated by its vacancy-free counterpart \cite{henley_prl_89},
\begin{eqnarray}
H_{\rm therm}
&=& \frac12\sum_{\mathbf q}
A(\mathbf q,\phi)\,
|\delta\theta({\mathbf q})|^2,\\
A(\mathbf q,\phi)
&=& 4J_2(1-\cos q_x\cos q_y) \nonumber \\
&&\quad +2J_1\cos\phi\,
(\cos q_y-\cos q_x).
\label{eq.thermal}
\end{eqnarray}
Performing the Gaussian integration over the $\delta\theta(\mathbf q)$, one obtains the renormalized mean-field free energy
\begin{eqnarray}
f(\phi)&=&  f_0 +\frac T2\int_{\rm BZ}\frac{d^2q}{(2\pi)^2}\ln \left[ \beta{A(\mathbf q,\phi)}\right]  \nonumber\\
&& -\frac{2J_1^2}{d^4}\,\sin^2\phi\sum_{\mathbf G}{}\frac{(\cos G_y-\cos G_x)^2}{A(\mathbf G,\phi)}
~,
\label{eq.Free_energy_vac}
\end{eqnarray}
per site, where $f_0$ is independent of $\phi$.

%%%%%%%%%%%%%%%%%%%%%%%%%%%%%%%%%%%%%%%%%%%%%%%%%%%%%%%%%
\paragraph{Oblique vector-chiral phase --}
%%%%%%%%%%%%%%%%%%%%%%%%%%%%%%%%%%%%%%%%%%%%%%%%%%%%%%%

\begin{figure}
\includegraphics[width=0.815\columnwidth]{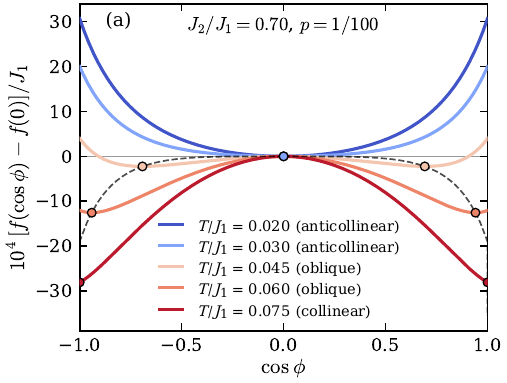} \includegraphics[width=0.155\columnwidth]{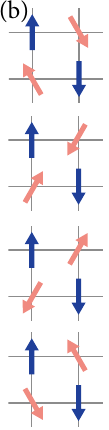}
\caption{(a) Renormalized mean-field free energy $f$  (measured relative to its value at $\cos\phi=0$) vs.\ $\cos \phi$  for  $J_2/J_1=0.70$, $p=1/100$, and several temperatures. Circles mark the global minima of $f$; the dashed line shows their evolution with $T$. For temperatures $T_1^\mathrm{MF} < T < T_2^\mathrm{MF}$, the position of the minima moves continuously from $\cos\phi=0$ to $|\cos\phi|=1$. (b) Four degenerate spin configurations in the vestigial oblique vector-chiral phase,
featuring sublattice angles $\phi=\phi_0,-\phi_0, \pi-\phi_0, -(\pi-\phi_0)$.}
    \label{fig:Free_Energy_MF}
\end{figure}

To analyze the renormalized mean-field theory,  we plot in Fig.~\ref{fig:Free_Energy_MF}(a) the free energy $f$ as a function of $\cos\phi$   for $J_2/J_1=0.70$, vacancy concentration  $p=1/d^2=1/100$, and a range of temperatures.
% from $T=0.020 J_1$ to $T=0.075 J_1$.
The figure shows that for $T<T_1^\mathrm{MF}\approx 0.035 \, J_1$,  the minimum of $f$ is at $\cos\phi=0$, implying that the system is in the anticollinear SVDW  state. In a similar vein, for $T > T_2^\mathrm{MF} \approx 0.067 \, J_1$, the minimum of $f$ is at $\cos \phi = \pm 1$,  corresponding to the collinear nematic phase.

For $T_1^\mathrm{MF} < T < T_2^\mathrm{MF}$, the minimum of $f$ is neither at $\cos \phi = 0$ nor at $\cos \phi = \pm 1$. Instead, it takes an intermediate value that changes continuously with temperature. The system is thus in an emergent  phase characterized by nonzero vector chirality $\langle\mathbf{M}_A \times \mathbf{M}_B\rangle$ and nonzero spin nematicity  $\langle \mathbf{M}_A \cdot \mathbf{M}_B\rangle$, whereas $\langle \mathbf{M}_A \rangle= \langle \mathbf{M}_B \rangle=0$ due to the Mermin-Wagner theorem. This phase can therefore be called a vestigial \emph{oblique} vector-chiral phase.  It features four distinct degenerate free energy minima  [see Fig.~\ref{fig:Free_Energy_MF}(b)] and spontaneously breaks a  $\mathbb{Z}_2 \times \mathbb{Z}_2$ symmetry. One broken $\mathbb{Z}_2$ corresponds to the reduction of the lattice rotation symmetry from $\mathbb C_4$ to $\mathbb C_2$ (broken in the nematic but not in the SVDW phase), and the other is the mirror symmetry in spin space (broken in the SVDW but not in the nematic phase).

%%%%%%%%%%%%%%%%%%%%%%%%%%%%%%%%%%%%%%%%%%%%%%%%%%%%%%%
\paragraph{Monte Carlo simulations --}
%%%%%%%%%%%%%%%%%%%%%%%%%%%%%%%%%%%%%%%%%%%%%%%%%%%%%%%%%%%%%
We employ Monte Carlo simulations to confirm the emergent phase beyond the approximations underlying the mean-field free energy  (Eq.~\ref{eq.Free_energy_vac}) and to further explore its properties. Our simulations use a combination of the Metropolis \cite{metropolis_jcp_1953} and over-relaxation \cite{creutz_prd_1987,kanki_loison_epjb_2005} algorithms, as cluster algorithms are not suitable due to the frustration of the Hamiltonian.  Simulation details will be presented in the Supplemental Materials \cite{SM}.
To analyze the data, we measure the sublattice staggered magnetizations $\mathbf{M}_A$ and $\mathbf{M}_B$ defined in Eq.\ (\ref{eq:sub-M}) and the angle $\phi$ between them. We recast the order parameters in terms of  $\cos\phi = \langle \hat{\mathbf{M}}_A \cdot \hat{\mathbf{M}}_B  \rangle$ and $\sin\phi = \langle(\hat{\mathbf{M}}_A \times \hat{\mathbf{M}}_B) \cdot \hat z\rangle$ for the collinear and anticollinear phases, respectively ($\hat{\mathbf{a}}$ denotes the unit vector in the direction of $\mathbf{a}$.)
Phase transitions are located via the Binder cumulants \cite{binder1981finite} $U_O=1-\langle O^4\rangle/3\langle O^2\rangle^2$, where $O\equiv \sin\phi$ or $\cos\phi$. We also use the specific heat $C_v$ to identify phase boundaries.

In the following, we show results for vacancy concentration $p=1/100$ and $J_2/J_1=0.7$. Results for other parameter sets are presented in the Supplemental Material \cite{SM}. Figures \ref{fig:full_set_compare_j2_0.70_p_1by100}(a) and \ref{fig:full_set_compare_j2_0.70_p_1by100}(b) show $|\cos \phi|$, $|\sin\phi|$ and $C_v$ over a wide temperature range for system sizes from $L=30$ to 240.
\begin{figure*}
\includegraphics[width=0.98 \textwidth]{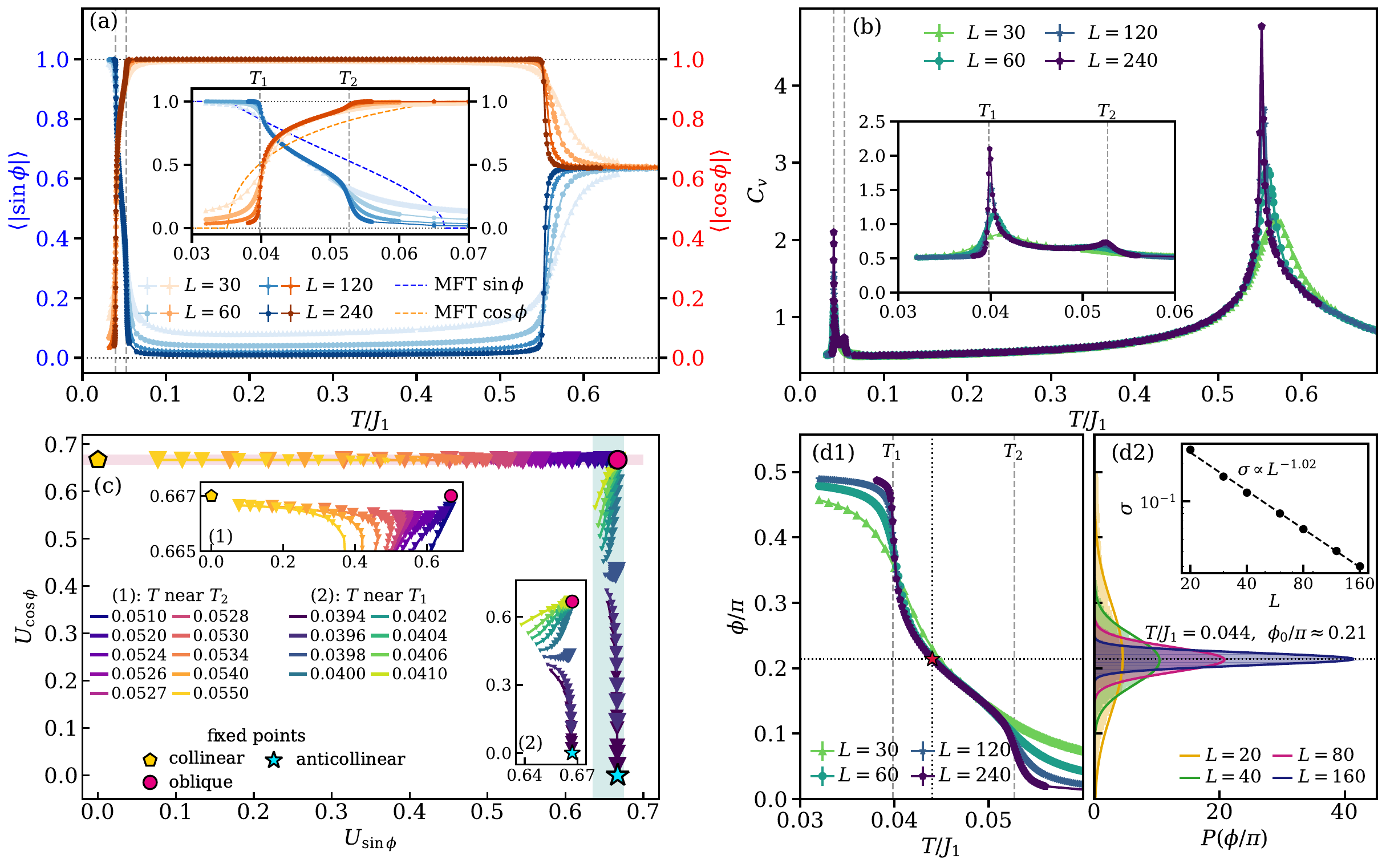}
\caption{Monte Carlo results for $J_2/J_1=0.70$ and a periodic vacancy array with $p=1/100$. (a) $\langle |\cos\phi | \rangle$ and $\langle |\sin\phi |\rangle$ vs.\ temperature $T$ for several system sizes $L$. Inset: Close-up of the low-temperature region. The dashed curves represent the results of the renormalized mean-field theory (Eq.~\eqref{eq.Free_energy_vac}). (b) Specific heat $C_v$ vs.\ temperature $T$ for several system sizes $L$. Inset: Close-up of the low-temperature region. Dashed lines mark $T_1$ and $T_2$. (c) Flow diagram of the Binder cumulants $U_{\sin \phi}$ and $U_{\cos\phi}$  for $L=40$ to $300$ (symbol size increases with $L$). The star, circle,  and pentagon symbols represent the anticollinear, oblique, and collinear fixed points, respectively. Insets: Close-ups of the shaded regions near $T_1$ and $T_2$. (d1) Sublattice  angle $\phi$ vs temperature $T$ for several system sizes $L$. Dashed vertical lines mark  $T_1$ and $T_2$ as well as the temperature of the histogram in the right panel. (d2) Histogram of $\phi$ at $T=0.044\, J_1$, folded into $[0,\pi/2]$, with  Gaussian fits. Inset: width $\sigma$ versus $L$. The statistical errors in all panels are comparable to or smaller than the symbol size.}
\label{fig:full_set_compare_j2_0.70_p_1by100}
\end{figure*}
The data show three phase transitions at $T_1=0.0398$, $T_2=0.0527$, and $T_3=0.55$ \footnote{$T_1$ and $T_2$ are much smaller than $T_3$. For temperatures $T\lessapprox T_2$,  the sublattice magnetizations $\mathbf{M}_A$ and $\mathbf{M}_B$ are therefore sizable in our moderately large systems. This does not violate the Mermin-Wagner theorem which requires that they vanish in the thermodynamic limit.}.
The transition at $T_3$ separates the paramagnetic and collinear phases and is not the topic of this Letter \footnote{Our value of $T_3$ for $p=1/100$ is just slightly below the transition temperature of about 0.56 found in Ref.\ \cite{loison_simon_prb_00,song_nuomin_prb_2025} for the vacancy-free system with  $J_2/J_1=0.7$.  These works actually show two extremely close transitions: The Ising nematic $\mathbb{Z}_2$ symmetry  is broken at $T=0.56465(8)$ while quasi-long-range spin order is established at $T=0.56271(5)$.}.

We are rather interested in the low temperature region depicted in the insets of Figs.\ \ref{fig:full_set_compare_j2_0.70_p_1by100}(a) and \ref{fig:full_set_compare_j2_0.70_p_1by100}(b). The inset of Fig.\ \ref{fig:full_set_compare_j2_0.70_p_1by100}(a) clearly shows the anticollinear vestigial SVDW phase, characterized by $\sin\phi=1$,  existing at low temperatures, $T<T_1$.  The collinear vestigial nematic phase with $\cos\phi=1$ exists at higher temperatures between $T_2$ and $T_3$. Between $T_1$ and $T_2$, both $\cos\phi$ and $\sin\phi$ are nonzero, placing the system into the oblique vector-chiral phase. Correspondingly,
the specific heat in the inset of Fig.~\ref{fig:full_set_compare_j2_0.70_p_1by100}(b) shows two peaks at temperatures $T_1$, and $T_2$.

In further support of the emergent oblique vector-chiral phase we display the Monte Carlo flow diagram of the Binder cumulants  $U_{\sin \phi}$ and $U_{\cos\phi}$ in Fig.~\ref{fig:full_set_compare_j2_0.70_p_1by100}(c). It  shows how the Binder cumulants evolve with increasing system size for several temperatures in the region around $T_1$ and $T_2$.  The three phases are represented by three different fixed points:  $U_{\sin \phi}=2/3, U_{\cos\phi}=0$   for the anticollinear SVDW phase,
$U_{\sin \phi}=0, U_{\cos\phi}=2/3$ for the collinear nematic phase, and $U_{\sin \phi}=2/3, U_{\cos\phi}=2/3$  for the emergent oblique phase. The figure demonstrates that the flow is attracted by the SVDW fixed point for $T<T_1$, by the nematic fixed point for $T>T_2$, and by the oblique vector-chiral fixed point for temperatures between $T_1$ and $T_2$.

Finally, Fig.~\ref{fig:full_set_compare_j2_0.70_p_1by100}(d) directly analyzes the relative angle $\phi$ between the sublattice staggered magnetizations $\mathbf{M}_A$ and $\mathbf{M}_B$. Panel (d1) shows that the average angle changes continuously  between $T_1$ and $T_2$. Moreover, the distribution of $\phi$ presented in panel (d2) for a prototypical temperature $T=0.044$ in the intermediate phase features a single peak whose width $\sigma$ decreases with system size as $\sigma \sim L^{-1}$, as expected in a uniformly ordered state. The continuously changing intermediate $\phi$ value in the emergent phase is thus caused by collective canting rather than a statistical mixture of collinear and anticollinear configurations, as would be the case for macroscopic phase coexistence. We have confirmed that this conclusion is also supported by analyzing the local sublattice angles \cite{SM}.

\begin{figure}
    \includegraphics[width=0.88\columnwidth]{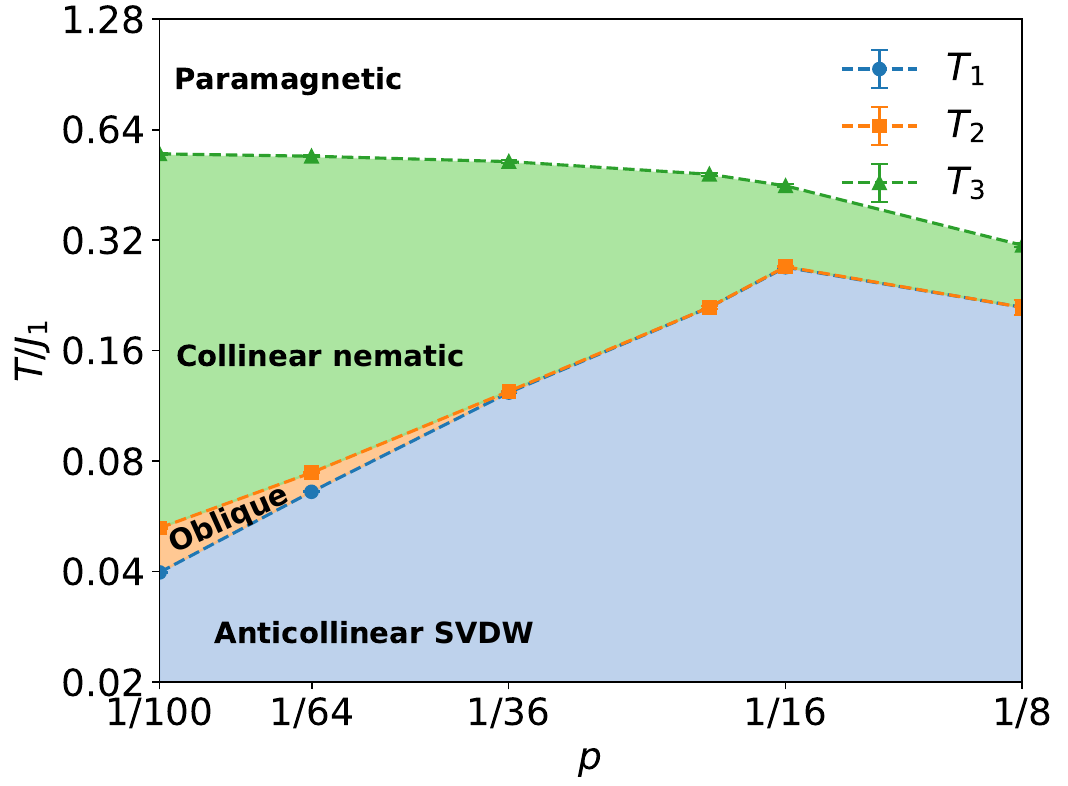}
    \caption{Phase diagram as a function of temperature $T$ and vacancy concentration $p$ (both on logarithmic scales for clarity) for $J_2/J_1=0.7$.
%The transition temperatures between the anticollinear and canted phases, between the canted and collinear phases, and  between the collinear and paramagnetic phases are denoted by $T_1$, $T_2$, and $T_3$, respectively.
  The symbols mark the results of simulation runs, whereas the dashed lines are guides to the eye, only.}
    \label{fig:numerical_phase_diag}
\end{figure}

To determine the phase diagram of the $J_1$--$J_2$ XY model with (periodic) vacancies as a function of $J_2/J_1$, vacancy concentration $p$, and temperature $T$, we have performed analogous Monte Carlo simulations for many different parameter sets. The $p-T$ phase diagram at fixed $J_2/J_1 = 0.7$ is presented in Fig.~\ref{fig:numerical_phase_diag}.
The figure shows that the emergent intermediate phase shrinks with increasing vacancy concentration. Phase diagrams for other values of $J_2/J_1$ are presented in the Supplemental Material \cite{SM}.

%%%%%%%%%%%%%%%%%%%%%%%%%%%%%%%%%%%%%%%%%
\paragraph{Random Vacancies. --}
\label{sec:random}
%%%%%%%%%%%%%%%%%%%%%%%%%%%%%%%%%%%%%%%%%
So far, we have investigated the competition between thermal ObD and structural ObD in the case of periodic vacancy arrays. We now ask what changes for random vacancies, i.e., random dilution of the lattice. The structural ObD mechanism for random vacancies does not qualitatively differ from the periodic vacancy case. However, it is well known that site dilution in the $J_1$--$J_2$ XY model (and other frustrated antiferromagnets) can produce vestigial random-field effects \cite{Fernandez88,henley_prl_89,fyodorov-shender-jpc91,kunwar_sen_prb_18,eric1, Vojta19}. In two dimensions, these random fields are generically  expected to destroy the vestigial nematic phase and the emergent oblique vector-chiral phase via domain formation beyond a characteristic breakup length $\ell_D$ \cite{imry_ma_prl_1975}. The SVDW phase, in contrast, is expected to survive for weak random fields \cite{miranda_almeida_prb_21}.

Nonetheless, there are several scenarios in which random-field effects are suppressed, permitting the observation of all three vestigial phases even for random vacancies. (i) For weak site dilution, the domain breakup length is exponentially large, $\ell_D \sim \exp(\mathrm{const}/p^2)$ \cite{Fernandez88}, making the domain physics hard or even impossible to observe  in experiments or simulations. Note that the extension of the oblique vector-chiral phase is largest for small impurity concentration $p$. (ii) Spatial correlations can completely suppress the vestigial random fields \cite{kunwar_sen_prb_18}, stabilizing all vestigial phases. We will consider the case of correlated dilution in the End Matter. (iii) In materials in which two-dimensional $J_1$--$J_2$ XY layers are weakly coupled in the third dimension, the Imry-Ma argument \cite{imry_ma_prl_1975} predicts that true long-range order survives for weak random fields, making all vestigial phases including the emergent oblique vector-chiral phase accessible.

%%%%%%%%%%%%%%%%%%%%%%%%%%%%%%%%%%%%%%%%%%%%%%%%%
\paragraph{Conclusions. --}
\label{sec-7}
%%%%%%%%%%%%%%%%%%%%%%%%%%%%%%%%%%%%%%%%%%%%%%%%%%%%%
Combining renormalized mean-field theory and large-scale Monte Carlo  simulations, we have shown that the competition between thermal ObD and structural ObD mechanisms stabilizes a distinct magnetic phase of matter. Specifically, in the $J_1$--$J_2$ XY model with vacancies, it induces an oblique vector-chiral phase in which the relative angle between the sublattice magnetizations changes continuously. It differs from the phases preferred by each of the ObD mechanism individually.   Its  order parameters and symmetries are summarized in Table \ref{tab:OP+SYM}.
\begin{table}
\renewcommand*{\arraystretch}{1.2}
	\begin{tabular*}{\columnwidth}{@{\extracolsep{\fill}}lcccc}
		\hline\hline
		         phase                   & $\mathbf{M}_A \cdot \mathbf{M}_B$ & $\mathbf{M}_A \times \mathbf{M}_B$ & $\mathbb{C}_4$  & mirror \\   \hline
        nematic                        &  $\ne 0$    & 0  &  broken         &     preserved            \\
		oblique vector-chiral   &  $\ne 0$    & $\ne 0$ &  broken  &broken  \\
		SVDW                          & 0  & $\ne 0$ & preserved & broken\\
         \hline\hline
	\end{tabular*}
	\caption{Vestigial phases of the frustrated $J_1 - J_2$ XY model, their order parameters, and their symmetries. $\mathbb{C}_4$ denotes the lattice rotation symmetry, and
     ``mirror'' stands for the mirror reflections in spin space.}
	\label{tab:OP+SYM}
\end{table}

We expect analogous phenomena in a wide range of systems in which entropic selection competes with weak energetic perturbations. For instance, in dipolar XY magnets, thermal fluctuations select a collinear state,  while random~\cite{prakash_henley_prb_1990} or regular~\cite{leblanc_debell_prb_2006} vacancies select a microvortex state. Frustrated systems with accidental degeneracies are natural candidates for similar emergent states, e.g., kagome lattice antiferromagnets that feature thermal ObD \cite{ChalkerHoldsworthShender92} and vacancy-induced spin textures~\cite{zhitomirsky_shenoy_prb_2025}. Other examples in two dimensions include triangular~\cite{chubukov_jolicoeur_prb_1992} and honeycomb~\cite{mulder_ganesh_prb_2010,consoli_vojta_prb_2024} magnets, and systems hosting $Z_q$ clock-anisotropies \cite{vishnu_prakash_prl_2025},

Pyrochlore XY antiferromagnets provide an interesting three dimensional testbed to study the interplay between thermal or quantum fluctuations that pick a non-coplanar state~\cite{Champion2003, McClarty2014,Zhitomirsky2012}, and vacancy induced ObD that prefers a co-planar state~\cite{maryasin_zhiomirsky_prb_2014,andreanov_mcclarty_prb_2015,gaudet_hallas_prb_2016}. A different class of materials where  emergent phases due to competition between different ObD mechanisms can be unravelled are the iron-based superconductors and other electronic nematics. In these systems, both nematic and spin-vortex phases are realized~\cite{fernandes_orth_arcmp_2019,meier_ding_npjqm_2018} and defect densities can be tuned by electron irradiation~\cite{hoyer_fernandes_prb_2016}.

Our results pose a number of important experimental and theoretical questions. They range from identifying such emergent phases in real materials, including systems with artificial vacancy arrays and materials with quenched disorder; a systematic exploration of the vestigial random-field effects produced by random vacancies; and the analysis of the phase transitions into the emergent phases. These remain tasks for the future.

\paragraph{Acknowledgments --}
P.K.V. and R.N. acknowledge funding from the Center for Quantum Information Theory in Matter and Spacetime, IIT Madras and from the Department of Science and Technology, Govt. of India, under Grant No.\ DST/ICPS/QuST/Theme-3/2019/Q69, as well as support from the Mphasis F1 Foundation via the Centre for Quantum Information, Communication, and Computing (CQuICC). P.K.V. acknowledges the use of the Aqua cluster at IIT Madras and the Mill cluster at Missouri S\&T \cite{MillHPC}. P.K.V. acknowledges partial support from the National Science and
Technology Council (NSTC) of Taiwan under Grant No.\ 114-2811-M-002-170. J.A.H acknowledges the financial support of CNPQ and FAPESP and thanks IIT Madras for a visiting position under the IoE program which facilitated the completion of this research work.

\bibliography{ref_j1_j2}

\section*{End Matter}
\label{sec:EM}

\paragraph{Correlated random vacancies. --} In the main part of this Letter, we have demonstrated the emergence of the oblique vector-chiral phase in the square-lattice $J_1$--$J_2$ XY model with periodic vacancies. We have also discussed several scenarios in which this phase can appear in the presence of random impurities. We now discuss in more detail one such route, viz., the suppression of the vestigial random fields by disorder correlations.

To recall, uncorrelated random vacancies in the $J_1$-$J_2$ XY model create a random field that couples to the relative sublattice angle $\phi$ \cite{Fernandez88,henley_prl_89,henley_jpa_88,prakash_henley_prb_1990,fyodorov-shender-jpc91} and destroys the vestigial nematic and oblique vector-chiral orders  via domain formation \cite{imry_ma_prl_1975}. Analogous random fields also appear in the  Ising~\cite{kunwar_sen_prb_18} and Heisenberg~\cite{miranda_almeida_prb_21} versions of the model.
The random field originates from nearest-neighbor vacancy pairs; appropriate anticorrelations forbidding such pairs thus remove the random field (at least at renormalization group tree-level) \cite{kunwar_sen_prb_18} \footnote{On symmetry grounds, random fields can still appear at loop-level under renormalization \cite{SVSN93}, but they are expected to be very weak such that the resulting exponentially large domain breakup length is hard or impossible to observe  in experiment and simulations}.

Here, we therefore investigate the square-lattice $J_1$--$J_2$ XY model with vacancies placed at random, but restricted to a single sublattice, say sublattice A. This builds the necessary spatial anticorrelation: No two vacancies occupy nearest-neighbor sites, suppressing the vestigial random fields \cite{kunwar_sen_prb_18}. The renormalized mean-field theory for this case of restricted random vacancies can be developed in complete analogy to the periodic vacancy array case, Eqs.\ (\ref{eq.expansion_ham}) to (\ref{eq.Free_energy_vac}). As in the periodic case, it yields an oblique vector-chiral phase between the anticollinear SVDW phase and the collinear nematic phase \cite{SM}.

\begin{figure}
    \includegraphics[width=\columnwidth]{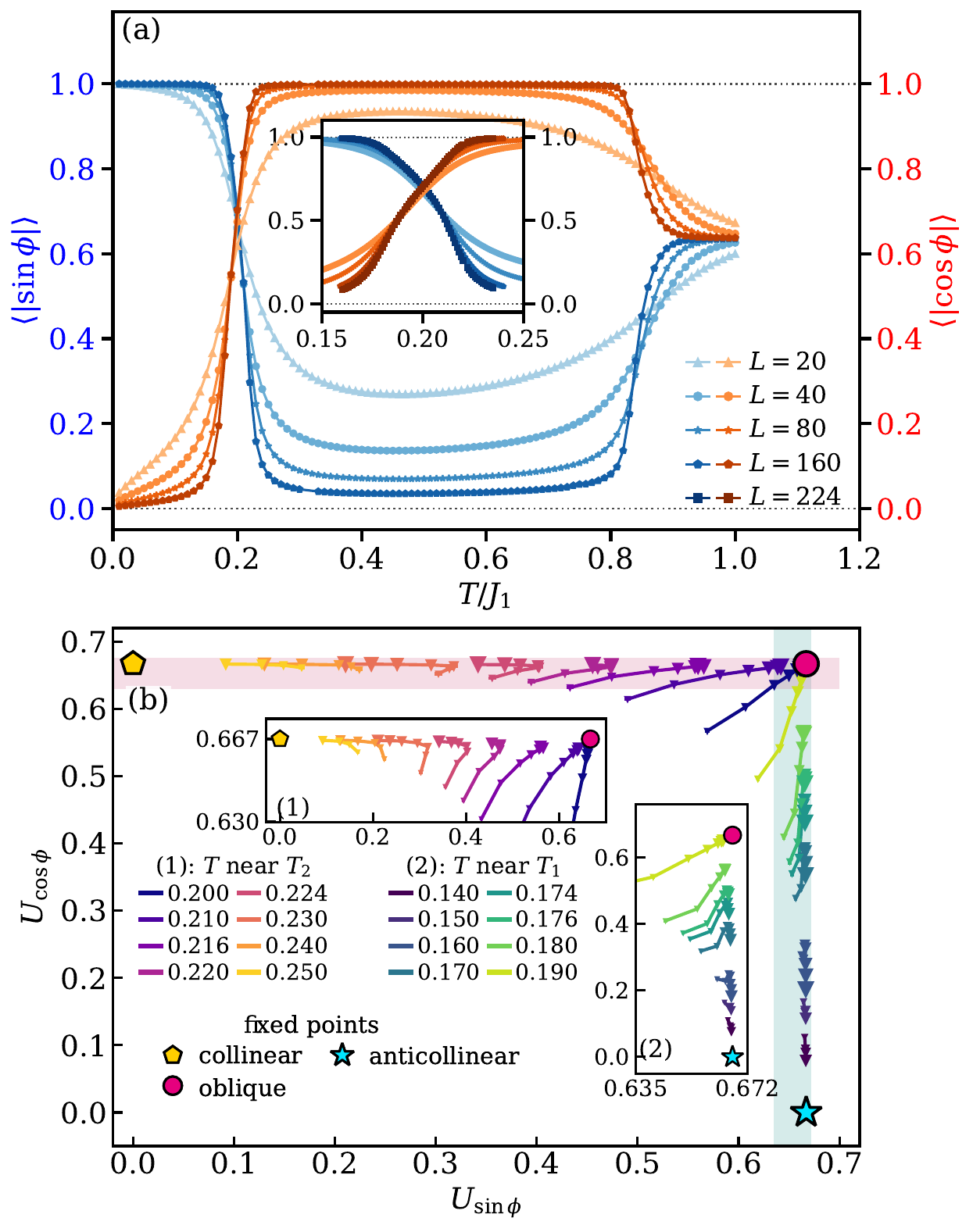}
    \caption{Monte Carlo results for the $J_1$--$J_2$ XY model with random vacancies restricted to sublattice $A$, with $J_2/J_1=1.0$ and $p=0.03$. (a) Order parameters $\langle |\cos\phi|\rangle$ and $\langle|\sin\phi|\rangle$ vs.\ temperature $T$ for system sizes $L=20$--$160$ (darker shades correspond to larger $L$). Inset: close-up of the low-temperature region for $L=40$--$224$. (b) Flow diagram of the Binder cumulants  $U_{\sin \phi}$ and $U_{\cos\phi}$  for $L=40$--$224$ (symbol size increases with $L$). The star, circle, and pentagon denote the fixed points of the anticollinear, oblique,  and collinear phases, respectively. Insets: close-up views of the shaded regions near $T_1$ and $T_2$. Data are averaged over  128 to 500 independent vacancy configurations; statistical errors are smaller than the symbol size.}
    \label{fig:em_sublattice_random}
\end{figure}

We have performed Monte Carlo simulations for the square-lattice $J_1$--$J_2$ XY model with random vacancies in sublattice A.  Figure~\ref{fig:em_sublattice_random} presents the results for $J_2/J_1=1.0$ and vacancy concentration $p=0.03$.
The order parameters $\sin \phi$ and $\cos \phi$ in panel (a) reveal the same sequence of phases as in the case of periodic vacancies. At the lowest temperatures, the system features the anticollinear SVDW phase ($\sin\phi=1$), followed by the emergent oblique vector-chiral phase in which both $\sin \phi$ and $\cos \phi$ are nonzero in the thermodynamic limit. At higher temperatures, the system is in the collinear nematic phase ($\cos\phi=1$), before becoming paramagnetic above $T \approx 0.9$.

 The Monte Carlo flow diagram of the Binder cumulants   $U_{\sin \phi}$ and $U_{\cos\phi}$ in Fig.~\ref{fig:em_sublattice_random}(b) confirms this picture. With increasing system size $L$ the flows approach the anticollinear SVDW fixed point ($U_{\sin \phi}=2/3, U_{\cos\phi}=0$), for temperatures $T < T_1 \approx 0.18$. For $T_1 < T < T_2 \approx  0.21$, the flow approaches the oblique fixed point ($U_{\sin \phi}=2/3, U_{\cos\phi}=2/3$). At temperatures $T_2 < T <T_3$, the flow goes towards the collinear nematic fixed point ($U_{\sin \phi}=0, U_{\cos\phi}=2/3$).

In summary, random vacancies, restricted to one sublattice, produce the same competition between thermal ObD and structural ObD as the periodic vacancy arrays studied in the main part of the paper. As in that case, the competition results in an emerging oblique vector-chiral phase between the SVDW phase and the nematic phase.

%%%%%%%%%%%%%%%%%%%%%%%%%%%%%%%%%%%%%%%%%%%%%%%%%%%%%%%%%%%%%%%%%%%%%
%supplmentary materials

\ifwithSM
  \clearpage
  \onecolumngrid
  \begin{center}
  \textbf{\large Supplemental Material for ``Emergent phase from competing order-by-disorder mechanisms''}\\
  \bigskip
  Pulloor Kuttanikkad Vishnu,$^{1, 2, 3}$, Pranay Patil,$^{1, 2}$ Rajesh Narayanan,$^{1, 2}$ Thomas Vojta,$^4$ and Jos\'e A. Hoyos$^5$\\
  \bigskip
$^1${Department of Physics, Indian Institute of Technology Madras, Chennai 600036, India}\\
$^2${Center for Quantum Information, Communication and Computation (CQuICC), \\Indian Institute of Technology Madras, Chennai 600036, India}\\
$^3${Department of Physics, National Taiwan University, Taipei 10617, Taiwan}\\
$^4${Department of Physics, Missouri University of Science and Technology, Rolla, Missouri 65409, USA}\\
$^5${Instituto de F\'{i}sica de S\~ao Carlos, Universidade de S\~ao Paulo,  S\~ao Carlos, SP 13560-970, Brazil}\\
\bigskip
 \end{center}
 \twocolumngrid
 \setcounter{equation}{0}\setcounter{figure}{0}\setcounter{table}{0}\setcounter{section}{0}
 \renewcommand{\theequation}{S\arabic{equation}}
 \renewcommand{\thefigure}{S\arabic{figure}}
 \renewcommand{\theHfigure}{S\arabic{figure}} 
 \renewcommand{\thetable}{S\arabic{table}}
 \renewcommand{\thesection}{S\Roman{section}}

%%%%%%%%%%%%%%%%%%%%%%%%%%%%%%%%%%%%%%%%%%%%%%%%%%%%%%%%%%%%%%%%
\section*{S1. Renormalized mean-field theory}
\label{sec:sm_free_energy}
%%%%%%%%%%%%%%%%%%%%%%%%%%%%%%%%%%%%%%%%%%%%%%%%%%%%%%%%%%%%%%%%

In this section, we derive the renormalized mean-field free energy of the square lattice $J_1$--$J_2$ XY model with vacancies,
\begin{equation}
    H=-J_{1}\sum_{\langle i,j\rangle}\epsilon_{i}\epsilon_{j}\,\mathbf{S}_{i}\cdot\mathbf{S}_{j}
    + J_{2}\sum_{\langle\langle i,j\rangle\rangle}\epsilon_{i}\epsilon_{j}\,\mathbf{S}_{i}\cdot\mathbf{S}_{j}~,
  \label{eq.j1_j2-xy_SM}
\end{equation}
 for both periodic vacancies and random vacancies restricted to sublattice A. Here, $\mathbf{S}_{i} = (\cos \theta_i, \sin \theta_i)$, and the quenched variables $\epsilon_i$ take values 0 (vacancy) and 1 (occupied site). We follow Henley and Prakash~\cite{henley_jpa_88,henley_prl_89} and expand the Hamiltonian up to Gaussian order in the fluctuations $\delta \theta_i$ of the local spin angle about a ground state configuration $\{\theta_i\}$. (This spin-wave approach captures the lifting of the ground state degeneracy by either ObD mechanism, but it does not describe the destruction of long-range order due to the Mermin-Wagner theorem.) This yields the approximate Hamiltonian
\begin{equation}
  H_{\rm SW} =  E_{0}+H_{\rm vac}+H_{\rm therm}~.
  \label{eq.expansion_ham_SM}
\end{equation}
Here,  $E_{0}$ is the ground-state energy in the absence of vacancies. It does not depend on the relative angle $\phi$ between the sublattice staggered magnetizations.
$H_\mathrm{vac}$ denotes the contribution of the vacancies, and $H_\mathrm{therm}$ contains the Gaussian fluctuations about the ground state.

\subsection*{Vacancy contribution}

We consider either a periodic vacancy superlattice of even lattice constant $d$ or random vacancies restricted to one sublattice. In either case, we can assume that all vacancies
 lie in sublattice $A$.  Removing an A spin deletes the four bonds to its nearest neighbors in sublattice $B$. For $\phi\neq0,\pi$, the deleted nearest-neighbor $x$ and $y$ bonds exert opposite torques. Thus a vacancy at position $\mathbf R$ produces a net torque on its four nearest neighbors that can be described by the Hamiltonian~\cite{henley_prl_89},
\begin{equation}
\delta H_\mathbf{R}
=-J_1\sin\phi \big(\delta\theta_{\mathbf R+\hat x}+\delta\theta_{\mathbf R-\hat x}-\delta\theta_{\mathbf R+\hat y}-\delta\theta_{\mathbf R-\hat y}\big).
\label{eq:deltaH_R_SM}
\end{equation}
Summing over all vacancy positions and going to Fourier space yields
\begin{equation}
H_{\rm vac}
= \sin\phi\sum_{\mathbf q}
\eta_{-\mathbf q}\,\delta\theta_{\mathbf q}~,
\label{eqH_vac_SM}
\end{equation}
with
\begin{equation}
\eta_{\mathbf q}=2J_1 L^{-1}(\cos q_y-\cos q_x)\rho_{\mathbf q}~, \quad \rho_{\mathbf q}=\sum_{\mathbf R}e^{{-i\mathbf q}\cdot\mathbf{R}}~.
 \end{equation}
 For the periodic array, $\rho_{\mathbf q}=pL^2 =L^2/d^2$ at the reciprocal superlattice vectors $\mathbf G$ and zero otherwise, reproducing Eqs.\
(\ref{eq.torque}) and (\ref{eq.torque_q}) in the main text. For vacancies placed at random on sublattice $A$, disorder averaging yields $\langle|\rho_{\mathbf q}|^2\rangle=L^2p(1-p)$.

\subsection*{Entropic contribution}

To estimate the entropic contribution responsible for thermal ObD, we expand $H$ to quadratic order in the angular deviations $\delta\theta_i$ from a ground state with angle configuration $\{\theta_i\}$. To leading order in $p$, the resulting spin-wave Hamiltonian is identical to that of the clean lattice
 \begin{equation}
 H_\mathrm{therm}=\frac12\sum_{\mathbf q}A({\mathbf q},\phi)|\delta\theta_{\mathbf q}|^2
 \end{equation}
 with
 \begin{eqnarray}
 A(\mathbf q,\phi)
&=& 4J_2(1-\cos q_x\cos q_y) \nonumber \\
&&\quad +2J_1\cos\phi\,
(\cos q_y-\cos q_x).
\end{eqnarray}

\subsection*{Renormalized mean-field free energy}

We can now compute the partition function of $H_{\rm SW}$ by performing the Gaussian integrations over the $\delta \theta_i$. This yields the free energy per site as a function of the relative angle $\phi$ between the sublattice staggered magnetizations.
 \begin{eqnarray}
 \label{eq.Free_energy_vac_SM}
 f(\phi) &=&  f_0 + \frac{T}{2}\int_\mathrm{BZ}  \frac{d^2q}{(2\pi)^2}\ln \left[\beta{A(\mathbf q,\phi)}\right] \\
  &&
 -\frac{2J_1^2}{L^2}\sin^2\phi  \int_\mathrm{BZ}  \frac{d^2q}{(2\pi)^2}   \frac{(\cos q_x-\cos q_y)^2\,|\rho_{\mathbf q}|^2}{A(\mathbf q,\phi)}  ~\nonumber
 \end{eqnarray}
where $f_0$ is independent of $\phi$.
For the case of a periodic vacancy superlattice this reduces to Eq.\ \eqref{eq.Free_energy_vac} of the main text.  For vacancies placed at random on sublattice $A$, we can average over the vacancy positions yielding $\langle |\rho_\mathbf{q}|^2 \rangle =  L^2 p$ (to linear order in $p$).
The term in the first line of Eq.\ (\ref{eq.Free_energy_vac_SM}) favors the collinear states $\phi=0,\pi$. The term in the second line
is largest in magnitude at $\phi=\pm\pi/2$ and favors anticollinear states.

%%%%%%%%%%%%%%%%%%%%%%%%%%%%%%%%%%%%%%%%%%%%%%%%%
\section*{S2. Order parameters}
%%%%%%%%%%%%%%%%%%%%%%%%%%%%%%%%%%%%%%%%%%%%%%%%

In this section, we discuss the plaquette order parameters that are often used in the literature to characterize the vestigial phases of the $J_1$--$J_2$ XY model.
A plaquette consists of a $2\times2$ square of lattice sites, labeled $i,j,k,l$ in clockwise order (see Fig.\ \ref{fig:lattice_SM}).
\begin{figure}
    \includegraphics[width=0.55\columnwidth]{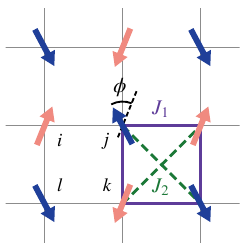}
    \caption{Schematic of the lattice.  $i,j,k,l$ denote the 4 sites of a plaquette.}
    \label{fig:lattice_SM}
\end{figure}

A local order parameter characterizing the vestigial nematic (collinear) order can be defined on a plaquette as  \cite{weber_mila_prb_12,miranda_almeida_prb_21}
\begin{equation}
 \kappa_{i}=\frac{(\epsilon_{i}\mathbf{S}_{i}-\epsilon_{k}\mathbf{S}_{k})\cdot(\epsilon_{j}\mathbf{S}_{j}-\epsilon_{l}\mathbf{S}_{l})}{4} ~.
\end{equation}
Analogously,  the anticollinear vestigial spin vorticity density wave (SVDW) phase can  be characterized by the local plaquette vector chirality
\begin{equation}
 \bm{\kappa}_{i}^\mathrm{SVDW}
    = (-1)^{x_{i}+y_{i}}
    \frac{(\epsilon_{i}\mathbf{S}_{i}-\epsilon_{k}\mathbf{S}_{k})\times(\epsilon_{j}\mathbf{S}_{j}-\epsilon_{l}\mathbf{S}_{l})}{4}
\end{equation}
where $x_i$ and $y_i$ are the coordinates of site $i$.
The corresponding local sublattice angle 
$\phi_{\rm loc}$  then follows from
    \begin{eqnarray}
    \cos \phi_{\rm loc}&=& \frac{(\epsilon_i\mathbf{S}_{i}-\epsilon_k\mathbf{S}_{k})\cdot(\epsilon_j\mathbf{S}_{j}-\epsilon_l\mathbf{S}_{l})} {|(\epsilon_i\mathbf{S}_{i}-\epsilon_k\mathbf{S}_{k})||(\epsilon_j\mathbf{S}_{j}-\epsilon_l\mathbf{S}_{l})|}~,
    \label{eq:phi_loc_cos}\\
    \sin\phi_{\rm loc}&=& \frac{(\epsilon_i\mathbf{S}_{i}-\epsilon_k\mathbf{S}_{k})\times(\epsilon_j\mathbf{S}_{j}-\epsilon_l\mathbf{S}_{l})} {|(\epsilon_i\mathbf{S}_{i}-\epsilon_k\mathbf{S}_{k})||(\epsilon_j\mathbf{S}_{j}-\epsilon_l\mathbf{S}_{l})|} \cdot \mathbf{\hat z} ~~.
\label{eq:phi_loc_sin}
\end{eqnarray}

In the main text, we are using global order parameters instead of $\kappa_i$ and $ \kappa_{i}^\mathrm{SVDW}$. They can be defined via the sublattice staggered magnetizations
\begin{equation}
\mathbf{M}_A = \sum_{i \in A} (-1)^{x_i} \mathbf{S}_{i}~, \quad \mathbf{M}_B = \sum_{i \in B} (-1)^{x_i} \mathbf{S}_{i}~,
\label{eq:sub-M_SM}
\end{equation}
Global nematic order is characterized by
\begin{equation}
\cos \phi = \langle \hat{\mathbf{M}}_A  \cdot \hat{\mathbf{M}}_B \rangle~ ,
\end{equation}
and global SVDW order can be quantified in terms of
\begin{equation}
\sin \phi =  \langle (\hat{\mathbf{M}}_A  \times \hat{\mathbf{M}}_B)   \cdot \hat{\mathbf{z}} \rangle~,
\end{equation}
where $\hat{\mathbf{a}}$ denotes a unit vector in the direction of $\mathbf{a}$.
We have confirmed that employing the local order parameters $\kappa_i, \kappa_i^\mathrm{SVDW}$ instead of the global sublattice angle $\phi$ yields the same phases and phase boundaries, see Figs.~\ref{fig:binder_for_diff_p_with_same_J2} and  \ref{fig:observables_J2_1.00_p_1by16} where $\kappa_i, \kappa_i^\mathrm{SVDW}$ are used for the analysis.

The oblique vector-chiral phase is characterized by a sublattice angle that is not a multiple of $\pi/2$. Consequently, the values of both $\langle \mathbf{M}_A  \cdot \mathbf{M}_B \rangle$ and $\langle \mathbf{M}_A  \times \mathbf{M}_B\rangle$ are nonzero. The global product order parameter $\sin2\phi\propto \cos\phi \sin\phi$ or the corresponding local product order parameter $\kappa_i \kappa_i^\textrm{SVDW}$ could be used to distinguish the oblique vector-chiral phase from the other vestigial phases. It vanishes in both the nematic phase and the SVDW phase, but it is nonzero in the oblique vector-chiral phase.

%%%%%%%%%%%%%%%%%%%%%%%%%%%%%%%%%%%%%%%%%%%%%%%%%%%%%%
\section*{S3. Monte Carlo simulations}
%%%%%%%%%%%%%%%%%%%%%%%%%%%%%%%%%%%%%%%%%%%%%%%%%%%%%%%%
\subsection*{Method}

We perform classical Monte Carlo simulations on $L\times L$ square lattices with periodic boundary conditions. In the case of periodic vacancy arrays, the linear system size $L$ is chosen commensurate with the vacancy array lattice constant. Monte Carlo cluster algorithms are not suitable for simulating the $J_1$--$J_2$ XY model because of the frustration of the Hamiltonian. Our simulations therefore employ a combination of the Metropolis \cite{metropolis_jcp_1953} and over-relaxation \cite{creutz_prd_1987,kanki_loison_epjb_2005} algorithms.

 A simulation run consists of a number of identical Monte Carlo units, each consisting of five single-spin Metropolis sweeps over the lattice followed by five over-relaxation sweeps. We use $10^{5}$ such units for equilibration and then perform $10^{4}$ measurements. Two consecutive measurements are separated by about $L/3$ Monte Carlo units to reduce correlations. We use linear system sizes up to $L=300$.  In the case of periodic vacancy arrays, we average the results over 4 to 16 independent runs. For the case of random vacancies, we average over  128 to 512 disorder realizations. Temperatures are measured in units of $J_1$.

Equilibration is confirmed, as usual, by comparing runs starting from a high-temperature spin configuration (paramagnetic or collinear) and runs starting from a low-temperature anticollinear spin configuration. At the lowest temperatures, a small fraction of the runs gets trapped in a metastable state and does not fully equilibrate.
This does not happen at temperatures at and above $T_2$. At $T_1$, the fraction of such runs is about 1\%. We have excluded these runs from the averages.

In the simulations of periodic vacancy arrays, vacancies are placed on a square superlattice with a pair of orthogonal basis vectors $\mathbf v_1=(a,b)$ and  $\mathbf v_2=(-b,a)$ with $a+b$ even, so that all vacancies lie on sublattice $A$.  This yields an impurity concentration  $p=1/(a^2+b^2)$. The results in the main text have been obtained for the special case $\mathbf v_1=(d,0)$ and  $\mathbf v_2=(0,d)$ with $d=10$, resulting in $p=1/100$.

\subsection*{Quantitative comparison between Monte Carlo results and renormalized mean-field theory}
\label{sec:mf_untruncated}
The inset of Fig.\ \ref{fig:full_set_compare_j2_0.70_p_1by100} in the main text compares the results of the renormalized mean-field theory and the Monte Carlo simulations for the same parameter set.

To find the mean-field solution, we numerically minimize  the free energy \eqref{eq.Free_energy_vac} (in the main text) as a function of $\cos\phi$  using a $400\times400$ Brillouin-zone grid. The mean-field transition temperatures  $T_1^{\rm MF}$ and $T_2^{\rm MF}$ follow from the vanishing slope of the free energy with respect to $\cos^2\phi$ at $\cos^2\phi=0$ and $1$, respectively.

For $J_2/J_1=0.70$ and $p=1/100$ we obtain $T_1^{\rm MF}\approx 0.035$ and $T_2^{\rm MF}\approx 0.067$  (see Fig.~\ref{fig:Free_Energy_MF} in the main text). Between  $T_1^{\rm MF}$ and $T_2^{\rm MF}$, the free energy minimum is 4-fold degenerate and moves continuously from $\cos\phi=0$ to $\cos\phi=\pm 1$. The Monte Carlo simulations reported in the main text give $T_1\simeq0.0398$ and $T_2\simeq0.0527$. The mean-field theory and the Monte Carlo simulations yield the same phase sequence and reproduce the continuous rotation of $\phi$ in the novel emergent phase. However, the mean-field theory  overestimates the extension of the oblique vector-chiral phase. We attribute this to the linear treatment of the spin relaxation around vacancies and the Gaussian treatment of thermal fluctuations.

%%%%%%%%%%%%%%%%%%%%%%%%%%%%%%%%%%%%%%%%%%%%%%%%%%
\section*{S4. Monte Carlo results}
%%%%%%%%%%%%%%%%%%%%%%%%%%%%%%%%%%%%%%%%%%%%%%%%%%%%%%%%%

In the main text, we have shown Monte Carlo results for $J_2/J_1=0.7$ and a periodic vacancy array with $p=1/100$. Here, we present results for several additional
parameter sets to discuss the effects of changing the vacancy concentration $p$ and the frustration ratio $J_2/J_1$.

In Fig. \ref{fig:binder_for_diff_p_with_same_J2}, we show plots of Binder cumulants $U_\kappa$ and $U_\kappa^\mathrm{SVDW}$ of the plaquette order
parameters $\kappa$  and $\kappa^\mathrm{SVDW}$  for impurity concentrations $p=1/64$, $1/36$, and $1/16$ for a fixed value $J_2/J_1=0.70$.
\begin{figure}
    \centering
        \includegraphics[width=0.90\columnwidth]{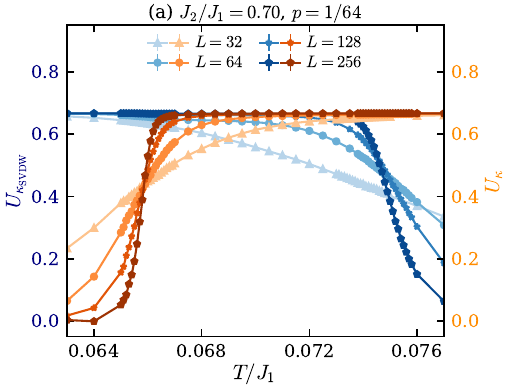}
        \includegraphics[width=0.90\columnwidth]{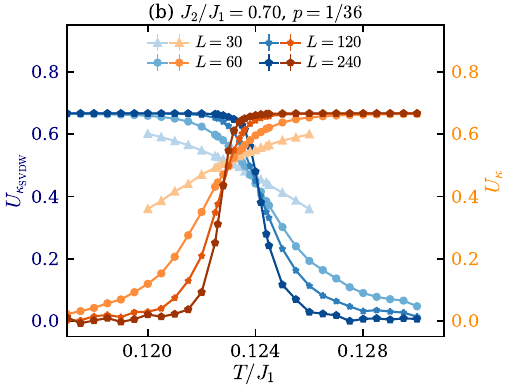}
        \includegraphics[width=0.90\columnwidth]{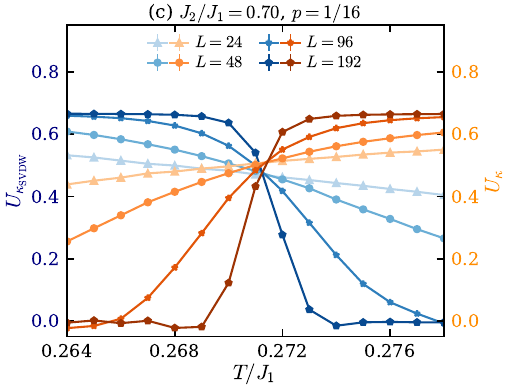}
    \caption{Binder cumulants $U_\kappa$ (right axis) and $U_\kappa^\mathrm{SVDW}$ (left axis) of the plaquette nematic and SVDW order parameters, respectively,  vs.\ temperature $T$ for various system sizes.  $J_2/J_1=0.7$ and vacancy concentrations a) $p=1/64$ b) $p=1/36$ and c) $p=1/16$. }
    \label{fig:binder_for_diff_p_with_same_J2}
\end{figure}
It is evident that the width of the intermediate oblique vector-chiral phase, in which both Binder cumulants are nonzero in the thermodynamic limit, shrinks with increasing vacancy concentration $p$. Within our numerical resolution, it has vanished at $p=1/16$.
\begin{figure*}
\includegraphics[width=\linewidth]{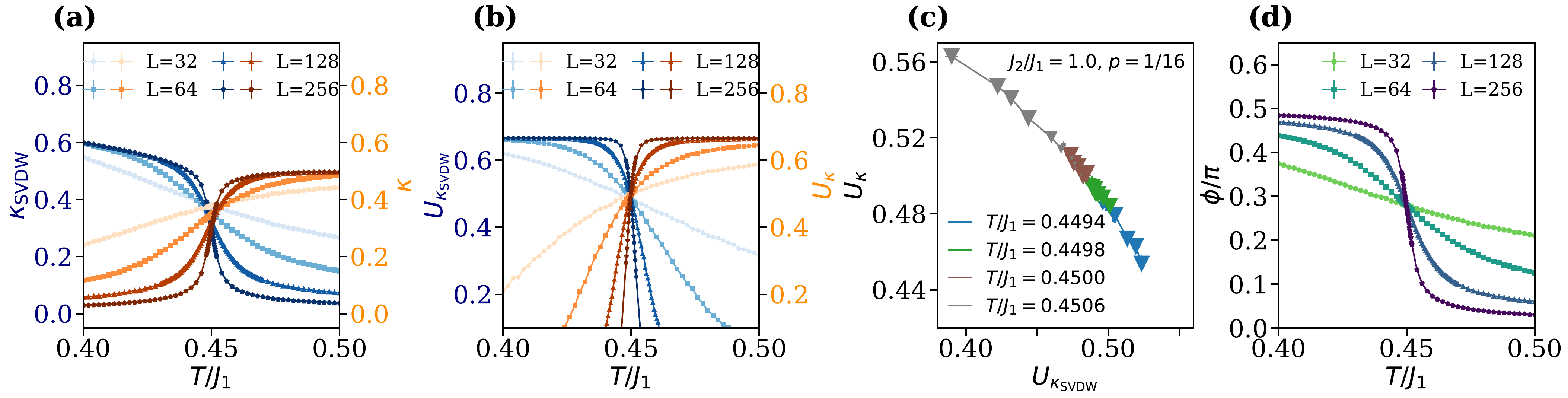}
    \caption{Monte Carlo results for  $J_2/J_1 = 1.00$ and $p = 1/16$ for four system sizes
$L$ (a) Collinear ($\kappa$, right axis) and anticollinear ($\kappa^{\rm SVDW}$, left axis)  order parameters vs.\ temperature $T$. (b) Corresponding Binder cumulants $U_{\kappa}$ and $U_{\kappa}^{\rm SVDW}$ vs\ $T$ (c) Monte Carlo flow diagram of the Binder cumulants $U_{\kappa}$ and $U_{\kappa}^{\rm SVDW}$ near the transition point. (d) Sublattice angle $\phi$. }
    \label{fig:observables_J2_1.00_p_1by16}
\end{figure*}
\begin{figure*}
    \includegraphics[width=0.95\textwidth]{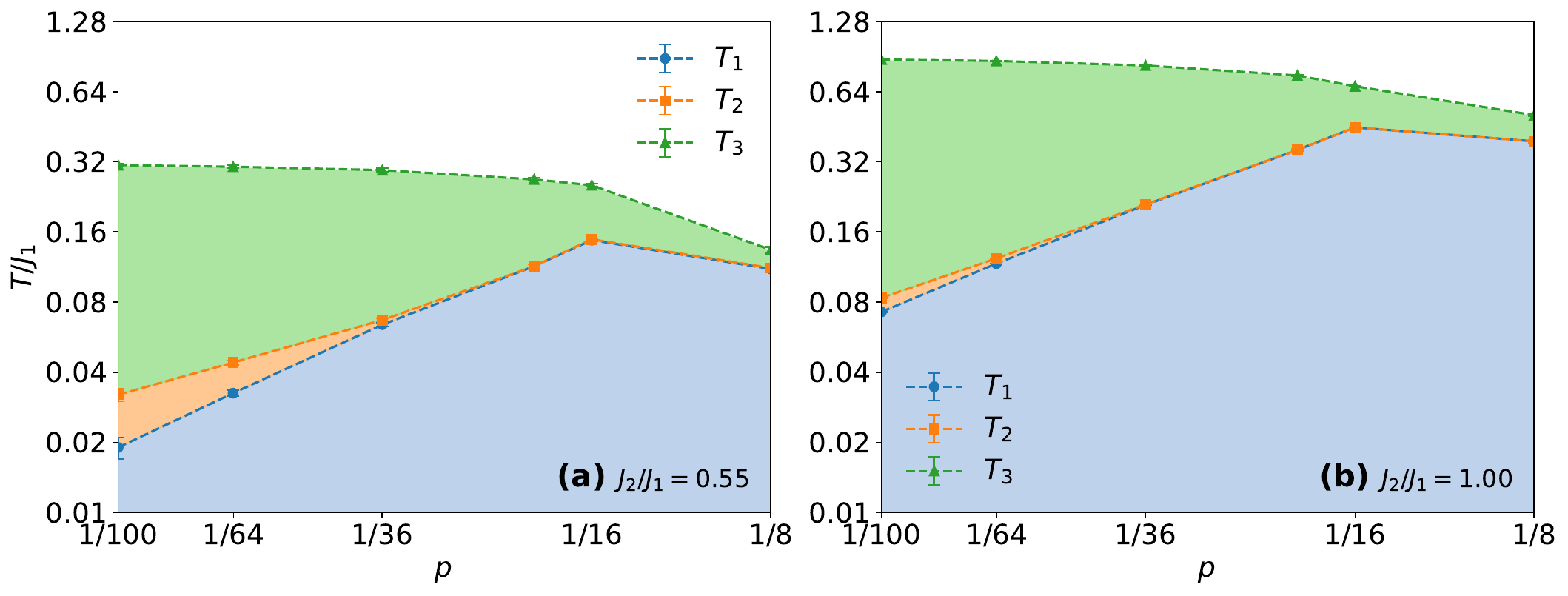}
    \caption{Phase diagrams as a function of temperature $T$ and the vacancy concentration $p$ on a logarithmic scale for the frustration parameters (a) $J_2/J_1=0.55$ and (b) $J_2/J_1=1.0$. The transition temperature from the anticollinear phase to the oblique vector-chiral phase is denoted by $T_{1}$; the transition temperature from the oblique phase to the collinear phase is denoted by $T_{2}$, and the transition temperature from the collinear phase to the paramagnetic phase is denoted by $T_3$.  The dots show simulation results, while the lines are guides for the eye only.}
    \label{fig:numerical_phase_diag_others}
\end{figure*}

In addition to the frustration ratio $J_2/J_1 =0.7$ discussed in the main text, we have also performed extensive simulations for $J_2/J_1 =0.55$ (just slightly above the threshold of 0.5 for sublattice order) and for  $J_2/J_1 = 1$. Figure~\ref{fig:observables_J2_1.00_p_1by16} presents results for $J_2/J_1=1.0$ and $p=1/16$.
The data do not show any indication of an intermediate phase between the nematic and SVDW phases.  Instead, the order parameters, Binder cumulants, and relative sublattice angle provide evidence for a direct transition between these two phases at  $T\approx0.45$. Correspondingly, the Monte Carlo flow diagram in Fig.\ \ref{fig:observables_J2_1.00_p_1by16}(c) does not show any curve approaching the intermediate fixed point (at which both Binder cumulants would equal $2/3$). Instead, at $T=0.4498$, the flow appears to switch from approaching the nematic fixed point to approaching the SVDW fixed point.

The $p-T$ phase diagrams resulting from the simulations at $J_2/J_1=0.55$ and 1 are presented in Fig.\ \ref{fig:numerical_phase_diag_others}.
The figure demonstrates that the intermediate oblique vector-chiral  phase shrinks as the value of the frustration ratio $J_2/J_1$ increases at fixed vacancy concentration $p$. It also shrinks with increasing $p$ at fixed $J_2/J_1$.

\subsection*{Histogram of the sublattice angle}
\begin{figure*}
    \includegraphics[width=\linewidth]{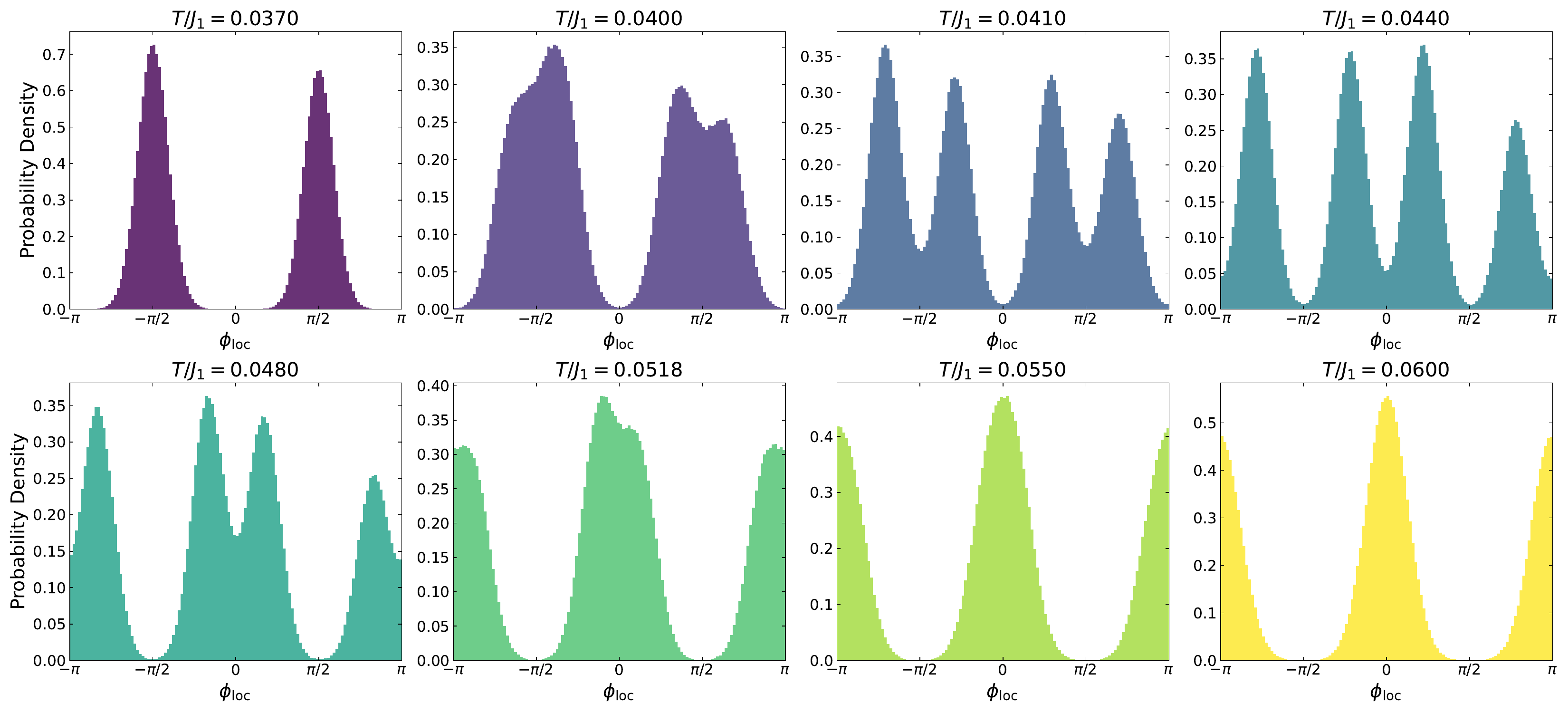}
   \caption{Histogram of the local sublattice angle $\phi_{\rm loc}$ for temperatures covering the SVDW phase, the oblique vector-chiral phase, and the nematic phase.  The data are averaged over 128 independent Monte Carlo runs for $J_2/J_1=0.70$ and $p=1/100$ on a lattice of size $L=60$.}
    \label{fig:combined_histogram_J2_0.70_p1by100}
\end{figure*}

In the main text, we studied the probability density of the global sublattice angle $\phi$ over the canonical ensemble, i.e., over the Monte Carlo measurements. The histogram in Fig.~\ref{fig:full_set_compare_j2_0.70_p_1by100}(d2) showed that the distribution of $\phi$  in the intermediate phase features a single peak whose widths shrinks with system size [when folded into the interval $(0, \pi/2)$]. This indicates that the continuously changing intermediate $\phi$ value in the intermediate phase is due to collective canting rather than a statistical mixture of collinear and anticollinear configurations.

Here, we complement this analysis by studying the probability density of the local sublattice angle $\phi_\textrm{loc}$ defined in Eqs.\ (\ref{eq:phi_loc_cos}) and (\ref{eq:phi_loc_sin}). This quantity provides further information about a potential global phase coexistence between the nematic and SVDW states inside the intermediate phase.
In Fig.~\ref{fig:combined_histogram_J2_0.70_p1by100}, we plot the histogram of  $\phi_{\rm loc}$,  over the full angle range $(-\pi,\pi)$,  for $J_2/J_1=0.70$ and a vacancy array with $p=1/100$.

The temperatures approximately cover the range from $T=0.037$ to $0.06$.  The data represent averages over 128 independent Monte Carlo runs. At low temperature, the angles $\phi_\textrm{loc}$ are narrowly distributed around $\pi/2$ and $-\pi/2$, as expected in the SVDW phase. At high temperatures, the peaks are centered around 0 and $\pi$ (nematic phase). In the oblique vector-chiral phase, the distribution features 4 peaks that correspond to the 4-fold degeneracy of the free energy in this phase. (The small differences between the heights of these peaks can be attributed to the only moderately large number of independent Monte Carlo runs.) The peaks move continuously with increasing temperature from the SVDW positions $\pm\pi/2$ to the nematic positions $0$ and $\pi$.    This provides further evidence for collective canting and against macroscopic phase coexistence between $T_1$ and $T_2$.

\fi
\end{document}